\documentclass[11pt,a4paper]{article}
\usepackage[utf8]{inputenc}
\usepackage[T1]{fontenc}
\usepackage{lmodern}
\usepackage[margin=2.5cm]{geometry}
\usepackage{graphicx}
\usepackage{booktabs}
\usepackage{tabularx}
\usepackage{amsmath}
\usepackage{xcolor}
\usepackage[numbers,sort&compress]{natbib}
\usepackage{tikz}
\usetikzlibrary{arrows.meta,positioning,fit}
\usepackage[hidelinks]{hyperref}
\usepackage{url}

\newcommand{\cp}{\texttt{credit-profile}}

\title{credit-profile: CRediT contributor-role profiles of researchers\\from open metadata and from full texts}
\author{Aman Arora\\
\small University of Nova Gorica, Vipavska 13, 5000 Nova Gorica, Slovenia\\
\small Slovenian Environment Agency (ARSO), Vojkova 1b, 1000 Ljubljana, Slovenia\\
\small \texttt{aman.arora@ung.si}}
\date{29 October 2026}

\begin{document}
\maketitle

\begin{abstract}
The Contributor Roles Taxonomy (CRediT) records who did what on a research paper, but the information is scattered: a
few publishers deposit roles as metadata, many print them only in an ``Author contributions'' statement, and most
papers carry none. We present \cp{}, an open-source toolkit that collects CRediT roles for one researcher's papers and
summarises them as a profile: how often the researcher held each role, by author position, and against a baseline drawn
from the researcher's own co-authors in the same position and team size, or from a sample of the field. Roles come from
open sources (OpenAlex, Crossref, Europe PMC) or, offline, from a reference-manager export and the full texts a user is
entitled to read, with nothing sent anywhere. The same profile is produced by a command-line tool, a single-file report
page that works offline, and a browser extension for the paper being read. Against roles tagged by a publisher in 201
papers, the statement parser assigns identical roles to 995 of 1,066 authors (93.3\%). Coverage is the main constraint:
open sources give roles for 4--19\% of the works of five example researchers, while full texts held locally raised one
researcher's coverage to 33\% of 66 papers. Profiles describe self-reported roles and are meant for context, not for
ranking people.
\end{abstract}

\section{Introduction}

As the number of authors on papers grows, an ordered list of names says little about what each person did. A
multi-stakeholder group therefore produced a taxonomy of contributor roles for scientific publications
\citep{Brand2015}, first proposed in 2014 \citep{Allen2014}. The Contributor Roles Taxonomy (CRediT) defines 14 roles,
from Conceptualization and Methodology to Supervision and Funding acquisition, and has been an ANSI/NISO standard since
2022 \citep{NISO2022,Lariviere2021}. Journals had introduced free-text contributorship statements since the late
1990s \citep{Lariviere2021}; CRediT made them comparable.

Inferring contributions from author order is error-prone \citep{Sauermann2017}. Contribution statements have instead
been used to study the division of labour across disciplines, team sizes and author positions
\citep{Lariviere2016,Lariviere2021}, task specialization across career stages \citep{RobinsonGarcia2020}, and gender
differences in labour roles \citep{Macaluso2016}. Journals have been urged to adopt CRediT, include it in article
metadata and require ORCID identifiers \citep{McNutt2018}, and a contributorship model that credits everyone who made a
substantial contribution has been argued for \citep{Holcombe2019}. Tools such as tenzing help teams plan and record
their contributions as they write \citep{Holcombe2020}.

These studies work with large publisher datasets, usually from PLOS. A different question is asked about individual
researchers, by hiring and promotion committees, by collaborators and by researchers themselves: what roles has this
person actually taken across their papers? Answering it requires gathering roles paper by paper from heterogeneous
sources, matching the right person on each author list, and putting the counts in context. At the same time,
responsible-metrics frameworks warn that indicators must support, not replace, qualitative judgement of individuals
\citep{DORA2012,Hicks2015,CoARA2022}. A tool for this purpose must therefore make its coverage, sources and uncertainty
visible.

This paper describes \cp{}, an open-source toolkit for that question. Its contributions are:
\begin{itemize}
\item a reader for roles in all the forms they appear in: Crossref deposits, JATS and Elsevier XML role tags, article
web pages, and free-text statements in text and PDF, with one parser shared by all interfaces;
\item a profile that reports coverage first and compares the researcher with their own co-authors in the same author
position and team size, or with a sample of their field, with confidence intervals;
\item two routes to the same profile: online from open sources, and offline from a reference-manager export and locally
held full texts;
\item a validation of the statement parser against publisher-tagged roles, and an account of coverage in practice.
\end{itemize}

\section{Design}

\subsection{Overview}

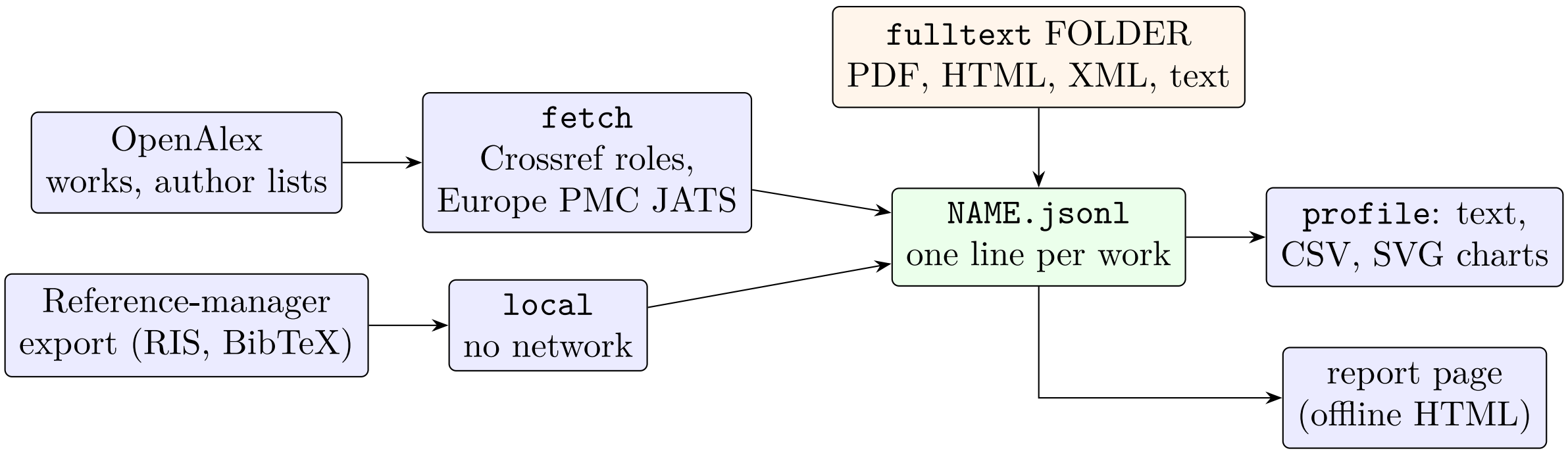
\begin{figure}[t]
\centering
\begin{tikzpicture}[node distance=6mm and 8mm, every node/.style={font=\small},
  box/.style={draw, rounded corners=2pt, align=center, minimum height=9mm, inner sep=4pt, fill=#1!8}, box/.default=blue]
\node[box] (oa) {OpenAlex\\works, author lists};
\node[box, below=of oa] (ref) {Reference-manager\\export (RIS, BibTeX)};
\node[box, right=of oa] (fetch) {\texttt{fetch}\\Crossref roles,\\Europe PMC JATS};
\node[box, right=of ref] (local) {\texttt{local}\\no network};
\node[box=green, right=14mm of fetch, yshift=-7.5mm] (jsonl) {\texttt{NAME.jsonl}\\one line per work};
\node[box=orange, above=of jsonl, yshift=2mm] (ft) {\texttt{fulltext} FOLDER\\PDF, HTML, XML, text};
\node[box, right=of jsonl] (prof) {\texttt{profile}: text,\\CSV, SVG charts};
\node[box, below=of prof] (page) {report page\\(offline HTML)};
\draw[-{Stealth}] (oa) -- (fetch); \draw[-{Stealth}] (ref) -- (local);
\draw[-{Stealth}] (fetch) -- (jsonl); \draw[-{Stealth}] (local) -- (jsonl);
\draw[-{Stealth}] (ft) -- (jsonl); \draw[-{Stealth}] (jsonl) -- (prof); \draw[-{Stealth}] (jsonl) |- (page);
\end{tikzpicture}
\caption{Two routes to one data file. Online, \texttt{fetch} takes the works from OpenAlex and roles from Crossref and
Europe PMC; offline, \texttt{local} takes them from a reference-manager export and its attached files. Either way,
\texttt{fulltext} adds roles from a folder of full texts, and the profile is drawn from the same file.}
\label{fig:pipeline}
\end{figure}

\cp{} has three front ends that share one core (Figure~\ref{fig:pipeline}). The command-line tool, a single Python module
with no dependencies, builds a researcher's data file, adds roles from full texts, and prints the profile with charts.
The report page is a single HTML file that runs offline in a browser and draws the same profile from the same file. A
browser extension, published for Firefox, shows the roles of the article in the current tab. The Python core and the
JavaScript core used by the page and the extension are kept in agreement by shared test fixtures: real article pages,
statements and author-matching cases that both must read identically.

\subsection{Where roles come from}

\begin{figure}[t]
\centering
\includegraphics[width=0.36\linewidth]{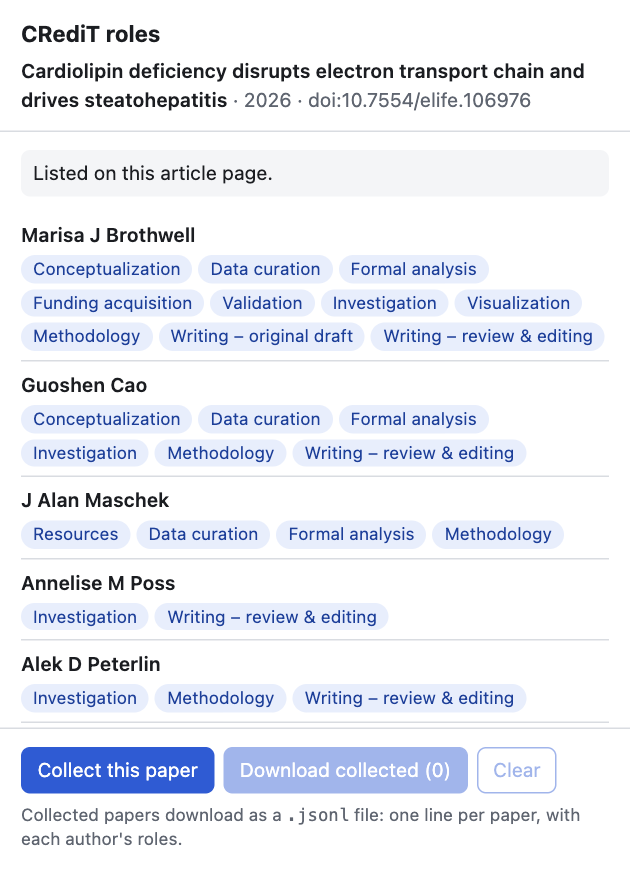}\hspace{6mm}
\includegraphics[width=0.36\linewidth]{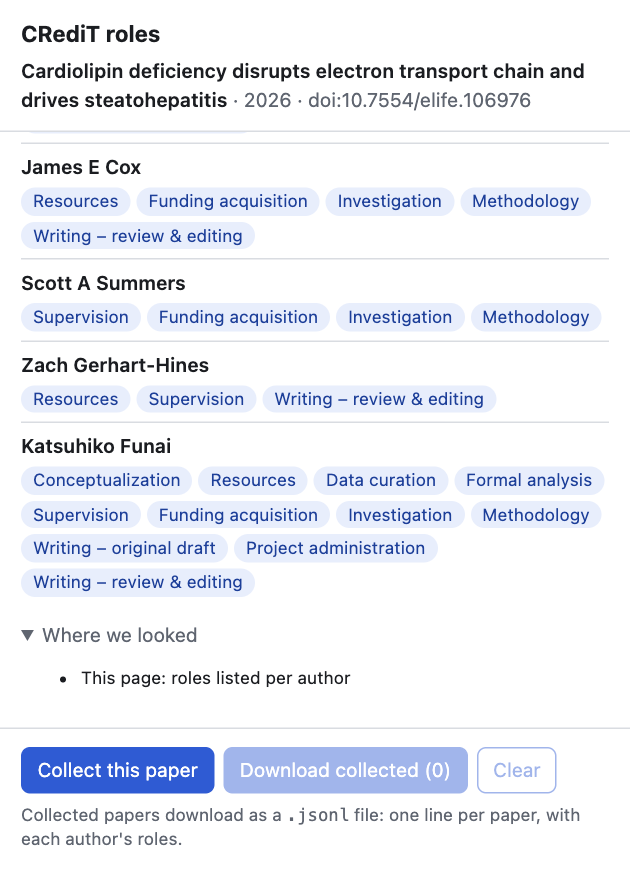}
\caption{The Firefox extension on an eLife article (doi:10.7554/eLife.106976): each author's CRediT roles as listed on
the article page (left) and, further down, ``Where we looked'', which records what each source gave (right). Papers
can be collected as they are read and downloaded as a data file for the report page.}
\label{fig:extension}
\end{figure}

For each work, \cp{} tries sources in order of reliability and stops at the first that names roles. Online, the works
and their author lists come from OpenAlex \citep{Priem2022}. Roles are then sought in Crossref's metadata
\citep{Hendricks2020}, where publishers can deposit them with each author, and in the open-access full text from Europe
PMC \citep{EuropePMC2014}, whose JATS XML may tag roles per author \citep{NISO2021JATS} or contain a statement. The
browser extension starts one step earlier, with the article page itself, where some publishers list roles under each
author, and reports which sources it consulted (Figure~\ref{fig:extension}).

Full texts that a user can read but that no open service provides (articles from a subscription, a publisher's
text-and-data-mining service, or the author's own copy) are added with \texttt{fulltext}: the user puts PDFs, saved
pages or XML in a folder, and each file is matched to one of the researcher's works by the DOI on its first page, a DOI
in its file name, or the work's title on its first page. A DOI found elsewhere in the text is never used, because a
paper's reference list cites other works, including the researcher's own. Elsevier's full-text XML is read directly: it
tags each author's roles with the CRediT term URIs.

Offline, the command \texttt{local} replaces OpenAlex with a reference-manager export (RIS or BibTeX from Zotero,
EndNote or Mendeley). It keeps the papers on which the given person appears, reads the full texts the export links to
first, then any folder, and makes no network request. Both routes write the same data file, one line per work with
the author list, each author's roles, the source of the roles and, where relevant, the statement text and the file it
came from, so that every role in a profile can be traced back.

\subsection{Reading statements}

Free-text statements come in many shapes: role first (``Conceptualization, R.C. and A.A.; data curation, R.C.''),
name first (``Romulus Costache: Conceptualization, Methodology.''), names then roles, with or without punctuation
between them (``D.A., M.A.H. and A.M.E. Supervision, review, and editing.''), and variants produced by PDF layout, such
as role labels run together when line breaks are lost. The parser tries each shape and keeps the one that
assigns roles to the most authors. Names are resolved against the paper's author list: ORCID where available, full
names, names written family-first, and initials, which must be unique on the paper. Only CRediT role names are read;
prose such as ``A.B. designed the study'' yields no roles rather than a guess, and a phrase that is not a CRediT
role within a list of roles (``data analysis'') is skipped. Roles read from a statement are marked
as such throughout.

\subsection{The profile}

\begin{figure}[t]
\centering
\includegraphics[width=\linewidth,trim=0 145 0 0,clip]{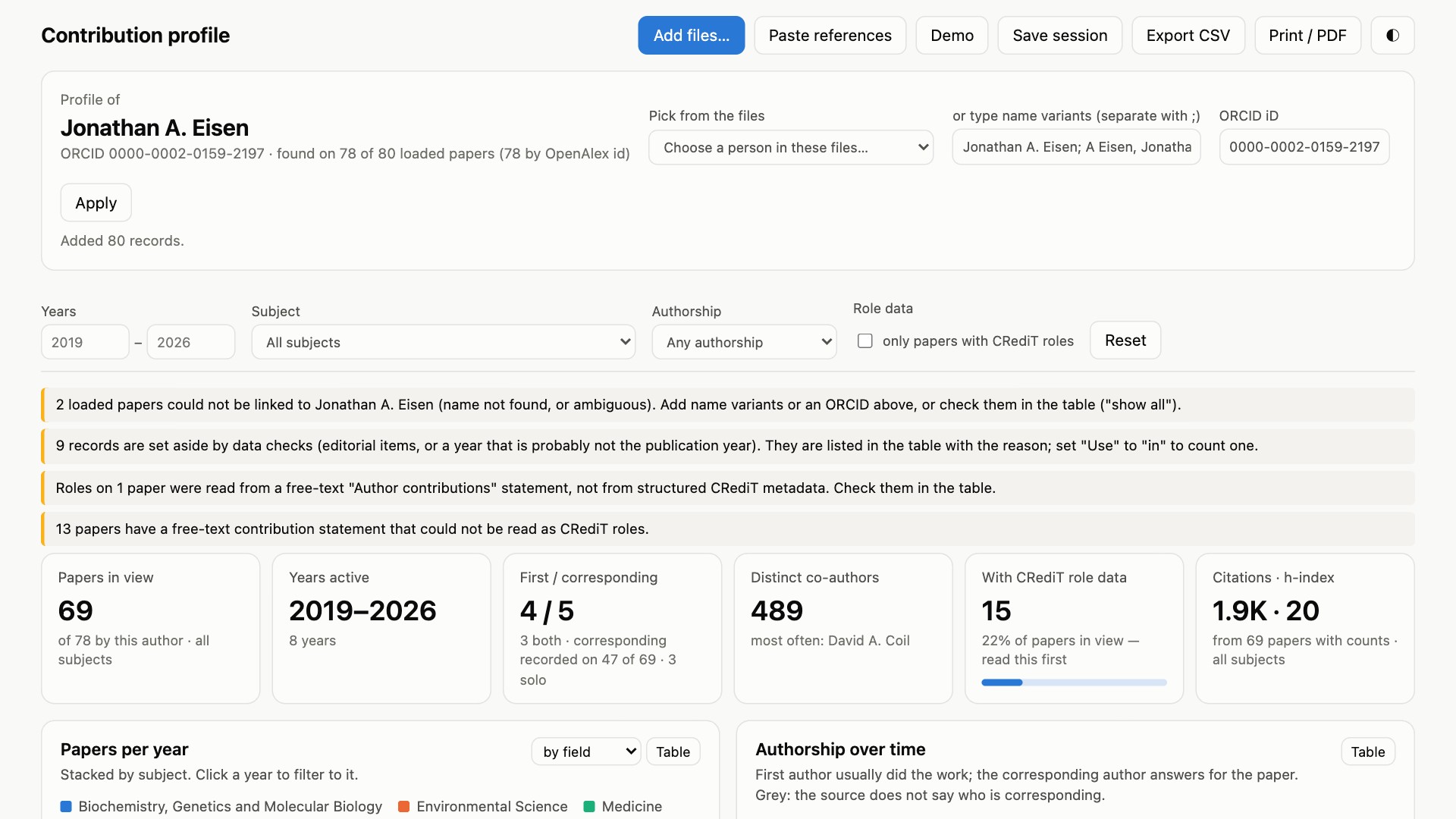}\\[2mm]
\includegraphics[width=\linewidth,trim=0 0 0 525,clip]{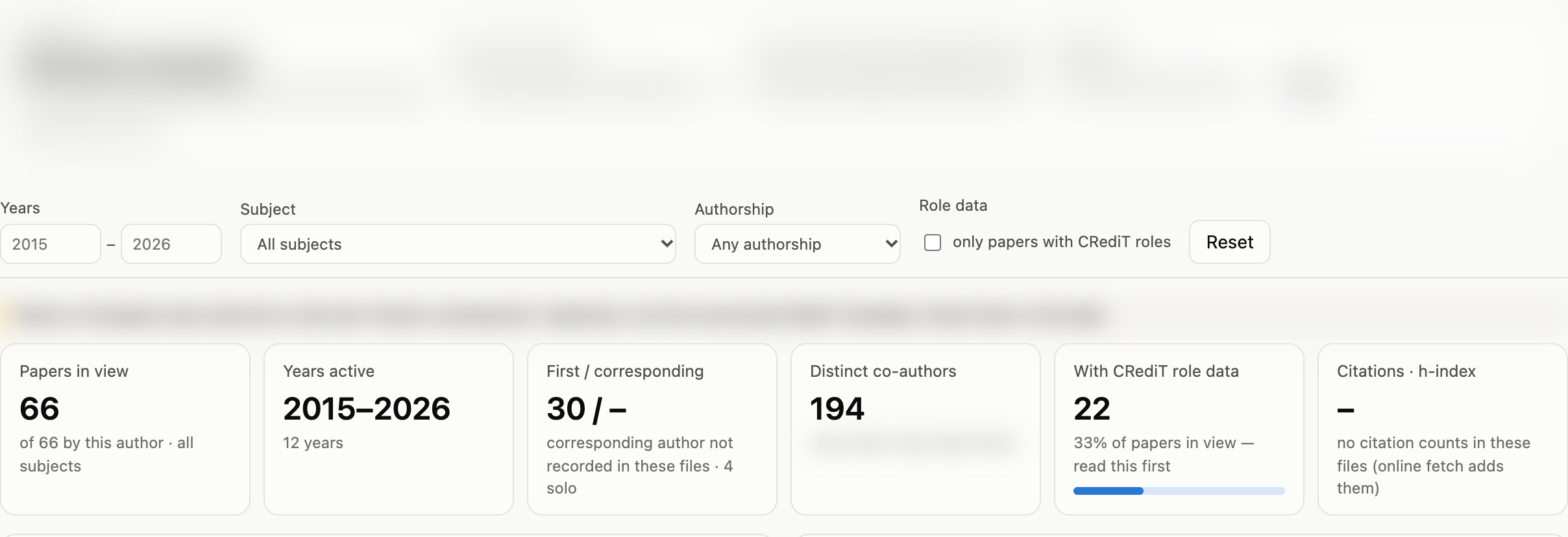}
\caption{Researcher summary in the report page. Top, online: Jonathan A.\ Eisen's 80 most recent works from
OpenAlex, matched by ORCID, with notices on unmatched papers, records set aside, and statements read or not read as
roles; tiles give papers in view, years active, first and corresponding authorships, co-authors, coverage of CRediT
roles and citations. Bottom, offline: the same tiles for a profile built with \texttt{local} from a review library and
its full texts (66 papers, 22 with roles); a reference-manager export carries no citation counts or corresponding
authors.}
\label{fig:overview}
\end{figure}

The profile first reports coverage: how many of the researcher's works have roles, and from which sources
(Figure~\ref{fig:overview}). The report page also states how many loaded papers could not be linked to the
researcher, which records its data checks set aside (editorial items, implausible years), and how many roles were read
from statements rather than structured metadata.

For each role it gives the number of papers on which the researcher held it, its share of the covered papers, fractional credit
(a role shared by $k$ authors counts $1/k$), and the split by author position (first, corresponding, middle or last).
 
Raw counts mostly reflect position and team size: senior authors in last position usually hold Supervision. The
\emph{role index} compares the researcher with their own co-authors in the same situation. For each covered paper, the
expected probability of each role is the rate at which the researcher's co-authors held it, on the researcher's own
papers, in the same author position and team-size band (1--2, 3--5, 6--10, 11--20, more than 20 authors). Cells with
fewer than ten co-author slots back off to position only, then to all positions, and the profile reports how often
this happened. The index is observed over expected: 1 is typical among the researcher's co-authors. Its 95\% interval
treats the observed count as Poisson and uses Byar's approximation \citep{Breslow1987}. Indices are not shown for fewer
than five covered papers. Two summary indices group roles into leadership (Conceptualization, Supervision, Funding
acquisition, Project administration) and hands-on work (Investigation, Data curation, Software, Formal analysis,
Validation). Optionally, a field index uses a random sample of papers from the subfield of each of the researcher's
papers as the baseline instead, excluding the researcher's own papers, with the size of each sample shown alongside.

\begin{figure}[t]
\centering
\includegraphics[width=0.48\linewidth]{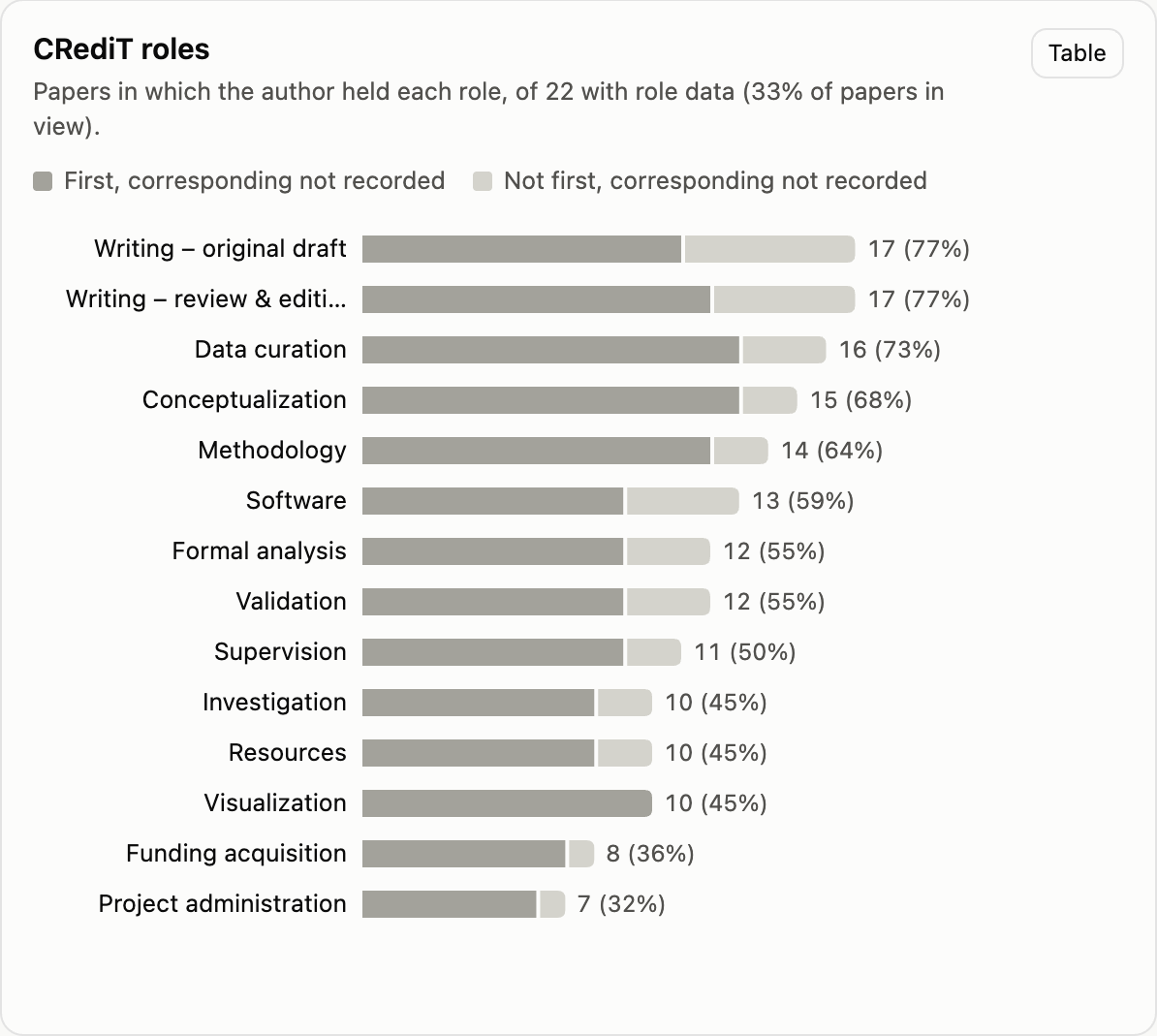}\hfill
\includegraphics[width=0.48\linewidth]{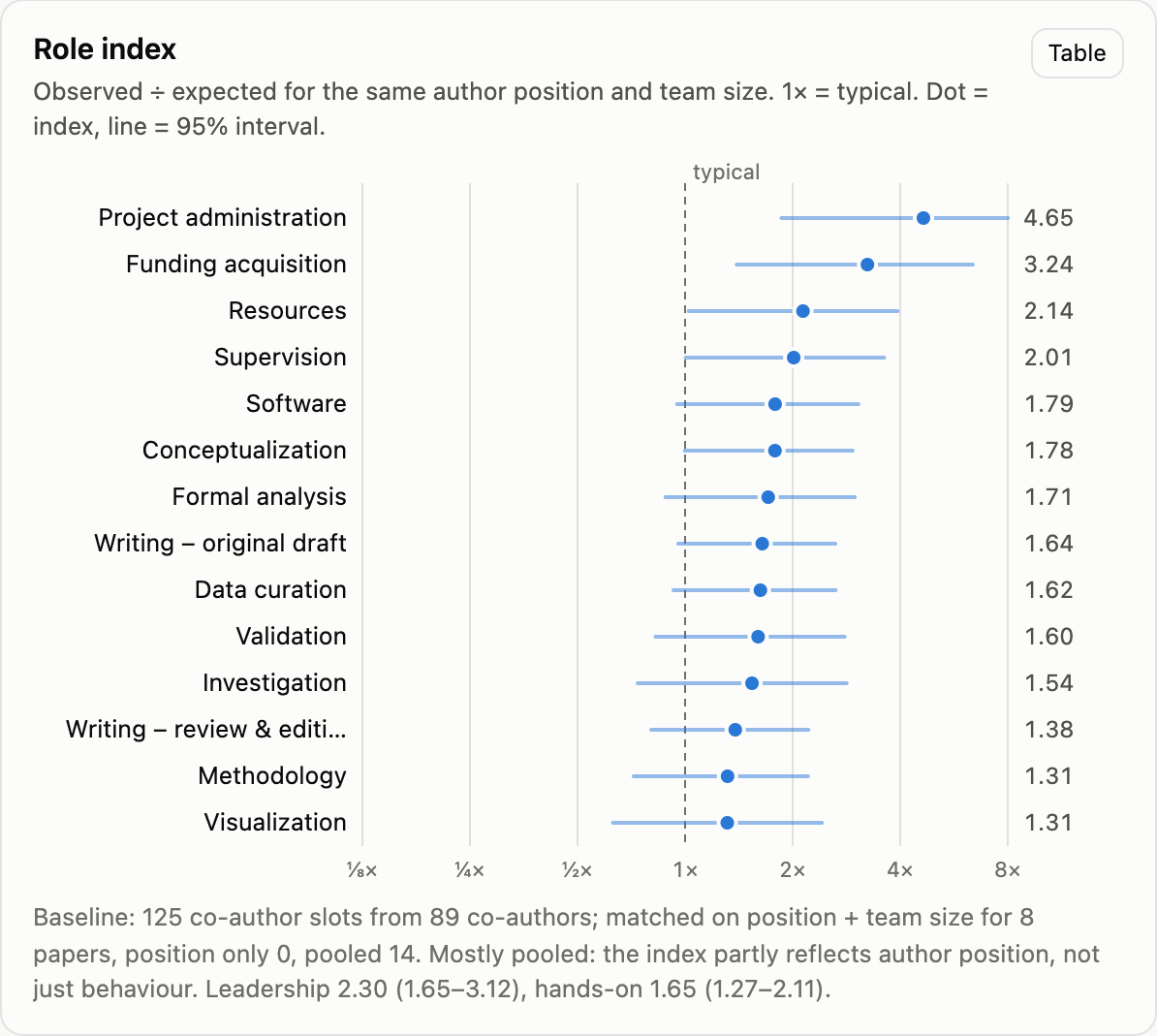}
\caption{Report page for a profile built offline from a review library and its full texts: roles by author position
(left) and the role index against the researcher's co-authors with 95\% intervals (right).}
\label{fig:index}
\end{figure}

Figure~\ref{fig:index} shows a profile built offline in the report page.

\section{Validation}

\subsection{Statement parsing against publisher tags}

Elsevier's full-text XML, available through its text-and-data-mining service, often contains both the roles tagged per
author by the publisher and the CRediT statement as text: 261 of 514 Elsevier files in a systematic-review corpus on
flood susceptibility mapping carried the tags. Parsing the statement against the same author list and comparing with
the tags gives an independent measure of the parser. Over 201 papers with both, the parser assigned identical roles to
995 of 1,066 authors (93.3\%), and to every author on 183 papers (Table~\ref{tab:validation}). The development fixes
made during this comparison raised agreement from 88.7\% (946 authors, 157 papers). Most remaining differences are
statements written as prose, which the parser deliberately does not read, and papers whose tags and statement disagree
with each other, so the figure is a lower bound on the parser's accuracy against the statements themselves.

\begin{table}[t]
\centering\small
\caption{Validation of role reading. Reference: an independent source for the same papers.}
\label{tab:validation}
\begin{tabularx}{\linewidth}{Xlr}
\toprule
Test & Reference & Result \\
\midrule
Statements in Elsevier XML (201 papers) & publisher's role tags & 995/1,066 authors (93.3\%) \\
Article web pages (eLife, IOP, PLOS) & Crossref deposit or JATS & 49/49 authors \\
PDFs: MDPI, PLOS, eLife & JATS or Crossref & 9/9, 8/8, 35/35 authors \\
Zotero library, 100 papers & manual reading & 42 statements; 20 fully read, 14 prose \\
BibTeX export, 33,774 entries & entry count & all read \\
\bottomrule
\end{tabularx}
\end{table}

\subsection{Real full texts}

Roles read from article web pages agreed with the publisher's Crossref deposit or the JATS XML for all 49 authors of
three real pages (eLife, IOP, PLOS), and roles read from PDFs agreed for MDPI (9/9), PLOS (8/8) and eLife (35/35)
authors. A user's Zotero library of 136 PDFs (100 distinct papers, mostly from publishers that refuse automated
access) contained 42 statements; the parser read roles for every author in 20 of them, and 14 were prose without CRediT
terms. A survey of four recent open-access articles from each of 20 publishers found the page layouts of the
reachable publishers readable, while seven publishers refused automated requests, which is why full texts are
supplied by the user rather than downloaded.

\subsection{Robustness}

Real inputs exposed failure modes that the toolkit now handles: a single malformed entry in a 33,774-entry BibTeX
export hid all but 1,409 entries until entry boundaries were made robust; a paper's own DOI had to be distinguished
from those in its references; and web pages saved under a \texttt{.pdf} name had to be detected by content. A
statement on an MDPI article page that gave initials followed by roles with no colon between them yielded no roles in
the browser extension until the parser read that layout; re-running both validations above with the change gave
identical results for every author. Two
data-source problems were found as well. In October 2026 OpenAlex recorded no PubMed Central identifiers: its
\texttt{has\_pmcid} filter matched none of 93,976 recent ecology articles although 17,970 were indexed in PubMed, so
\cp{} looks up identifiers in Europe PMC instead. And OpenAlex split two of four example researchers into two records
under one ORCID, one holding the newest papers; fetching by ORCID now gathers every record.

\section{Coverage in practice}

Coverage, not parsing, limits what a profile can say (Table~\ref{tab:coverage}). Online, 15 of the 80 most recent
works of the microbiologist Jonathan A.\ Eisen carry roles, 14 of them tagged by the publisher in Europe PMC. Of the 65
without, 25 are not research articles (preprints, errata, datasets, peer reviews) and 15 have statements written as
prose, so most of the gap is structural rather than a matter of access. For four authors in flood-hazard research,
open sources gave roles for 0--15 works each; 35 open-access full texts added 3--7 each, leaving coverage at 4--5\% of
their works. Offline, from a review library and its full texts, one of these researchers had roles for 22 of 66 papers
(33\%; the export listed two of them twice), against one of 165 works by the online route alone.
Figure~\ref{fig:overview} shows the summary the report page gives for each route.

\begin{table}[t]
\centering\small
\caption{Works with CRediT roles, online and after adding full texts (25 October 2026).}
\label{tab:coverage}
\setlength{\tabcolsep}{4pt}
\begin{tabular}{lrrrr}
\toprule
Researcher & Works & Open sources & Added from full texts & With roles \\
\midrule
Jonathan A.\ Eisen (80 most recent) & 80 & 15 & -- & 15 (19\%) \\
Romulus D.\ Costache & 165 & 1 & 7 & 8 (5\%) \\
Binh Thai Pham & 328 & 15 & 3 & 18 (5\%) \\
Quoc Bao Pham & 270 & 7 & 4 & 11 (4\%) \\
Heather McGrath & 57 & 0 & 3 & 3 (5\%) \\
\midrule
R.\ D.\ Costache, offline (review library) & 66 & -- & 22 & 22 (33\%) \\
\bottomrule
\end{tabular}
\end{table}

Field baselines face the same constraint. Of 300 randomly sampled Ecology articles, 158 were open access in PubMed
Central and 58 of those had roles; for Molecular Biology the figures were 300, 168 and 68. \cp{} therefore warns when a
field sample has fewer than 100 papers with roles.

\section{Limitations and responsible use}

CRediT roles are self-reported by author teams. Honorary and ghost authorship are not rare: in six high-impact medical
journals, 21.0\% of articles had honorary or ghost authors \citep{Wislar2011}, and roles can be inflated in the same
way. Many teams list Writing -- review \& editing for everyone, degrees of contribution (lead, equal, supporting) are
rarely recorded, and coverage is uneven: researchers who publish in journals that tag roles look more complete. The
index compares a researcher with their own co-authors, not with the field, unless a field sample is used, and its
intervals are wide for the small numbers typical of one person. \cp{} reports coverage before any index and marks
roles read from statements for these reasons. In line with DORA, the Leiden Manifesto and the CoARA agreement
\citep{DORA2012,Hicks2015,CoARA2022}, profiles should give context to a qualitative assessment, never rank people.

Full texts are read only from files the user supplies. The tool does not download from publishers or from platforms
whose terms forbid automated access, and it leaves the question of entitlement to the user, as with any local text
analysis.

\section{Availability}

\cp{} is released under the MIT licence at \url{https://github.com/ami01/credit-profile}.
Archived release: \href{https://doi.org/10.5281/zenodo.23762504}{doi:10.5281/zenodo.23762504}. The command-line tool runs on Python 3.9 or later with no dependencies; the
report page is a single HTML file; the browser extension is available from Firefox Add-ons
(\url{https://addons.mozilla.org/firefox/addon/credit-profile-credit-roles/}). The repository includes a
tutorial with 35 open-access articles under CC BY 4.0 and the test fixtures used for validation.

\section*{AI usage disclosure}
The software, its documentation and a first draft of this manuscript were produced with the assistance of Claude
(Anthropic, model Claude Opus 5.5) working under the author's direction. All validation runs reported here were
executed and their outputs checked against the stated references; the author reviewed the code, the results and the
text and takes full responsibility for them. References were retrieved from Crossref by DOI and checked against their
abstracts.

\section*{Acknowledgements}
This work was completed during the author's SMASH postdoctoral fellowship at the University of Nova Gorica,
funded by the European Union's Horizon Europe research and innovation programme under the Marie
Sk\l{}odowska-Curie COFUND grant agreement No 101081355.

\bibliographystyle{unsrtnat}
\bibliography{refs}

\end{document}